\documentclass[12pt]{article}

\usepackage{amsmath,amsfonts,amssymb,amsthm}
\usepackage{xcolor}
\usepackage{natbib}
\usepackage{graphicx}
\usepackage{tikz}
\usetikzlibrary{arrows.meta,decorations.pathreplacing,calc}
\usepackage{hyperref}

\hypersetup{
    colorlinks=true,
    citecolor=blue,
    linkcolor=blue,
    urlcolor=blue
}

\newtheorem{theorem}{Theorem}
\newtheorem{lemma}{Lemma}
\newtheorem{proposition}{Proposition}
\newtheorem{assumption}{Assumption}
\newtheorem{remark}{Remark}

\begin{document}

\title{The Logarithmic Threshold for Consensus Under Expanding Communication Epochs}

\author{Ehud~Lehrer and Dimitry~Shaiderman%
\thanks{This work was supported by the ISF under Grant 1598/25.}%
\thanks{E.~Lehrer is with the Durham University Business School, Durham University, Durham, United Kingdom (e-mail: ehud.m.lehrer@durham.ac.uk).}%
\thanks{D.~Shaiderman is with the Einstein Institute of Mathematics, The Hebrew University of Jerusalem, Jerusalem 9190401, Israel.}%
}

\maketitle

\begin{abstract}
We study discrete-time consensus among $n$ agents in time-varying directed networks when the durations $\Delta_k$ of strongly connected communication epochs expand without bound. In cut-balanced networks, including symmetric and doubly stochastic systems, consensus holds regardless of how fast $\Delta_k$ diverges. Without cut-balance, however, consensus depends on the growth rate of the epochs. Using elementary forward-reachability arguments across blocks of $n-1$ epochs, we establish a summability criterion implying that consensus holds whenever $\Delta_k \le c \log k + \beta$ with $c = \bigl((n-1)\log(1/\eta)\bigr)^{-1}$, where $\eta$ is the uniform lower bound on positive weights. For every $n \ge 3$, a leaky-relay network demonstrates that the logarithmic scale is sharp: consensus can fail when $\Delta_k = \Theta(\log k)$. Finally, whenever $\Delta_k = o(\log k)$, we show that consensus is achieved at the stretched-exponential rate $O\bigl(\exp(-t^{1-\delta})\bigr)$ for every $\delta \in (0,1)$.
\end{abstract}


\section{Introduction}\label{sec:intro}

Consider a finite set of agents $N = \{1, \dots, n\}$ ($n \ge 2$) updating opinion vectors $x_i(t) \in \mathbb{R}^d$ in discrete time $t \in \mathbb{N}_0 = \{0, 1, 2, \dots\}$ through repeated convex averaging \citep{DeGroot1974, Tsitsiklis1984}:
\begin{equation} \label{eq:dynamics}
x_i(t+1) := \sum_{j=1}^n w_{ij}(t) x_j(t), \quad \forall i \in N, \; \forall t \geq 0,
\end{equation}
where each $W(t) = [w_{ij}(t)]_{i,j=1}^n$ is a row-stochastic matrix (non-negative entries with $\sum_{j=1}^n w_{ij}(t) = 1$ for all $i \in N$). The active directed edge set at time $t$ is $E(t) := \{(j, i) \in N \times N : w_{ij}(t) > 0\}$, i.e., $(j, i) \in E(t)$ if and only if the opinion of agent $i$ at time $t+1$ places positive weight on agent $j$'s opinion at time $t$. Following the standard convention for time-varying averaging chains \citep{Moreau2005, TouriNedic2011, BoloukiMalhame2015}, we say that $\{W(t)\}_{t \ge 0}$ achieves \emph{consensus} if for every starting time $t_0 \ge 0$ and every initial profile $x(t_0) = (x_1(t_0),\dots,x_n(t_0)) \in (\mathbb{R}^d)^n$, there exists $x^* \in \mathbb{R}^d$ such that $\lim_{t \to \infty} x_i(t) = x^*$ for all $i \in N$.

We consider the following model assumptions on the influence weights and connectivity between agents along time-varying epochs.

\begin{assumption}[Uniform Positive Weights and Epoch Connectivity] \label{ass:main}\
\begin{enumerate}
    \item[1)] \emph{Self-Confidence and Uniform Lower Bound:} There exists a threshold $\eta \in (0, 1]$ such that for every $t \ge 0$ and all $i, j \in N$, $w_{ii}(t) \ge \eta$, and $w_{ij}(t) > 0$ implies $w_{ij}(t) \ge \eta$.
    \item[2)] \emph{Strong Epoch Connectivity:} There exists an increasing sequence of times $0 = \tau_0 < \tau_1 < \tau_2 < \dots$, for which the epoch communication graphs $G(I_k) := \bigl(N, \bigcup_{t \in I_k} E(t)\bigr)$, $k \ge 1$, where $I_k := \{\tau_{k-1}, \dots, \tau_k - 1\}$, are strongly connected for every $k \ge 1$. That is, for each epoch $I_k$, the graph $G(I_k)$ contains a directed path from agent $i$ to agent $j$ for every two agents $i, j \in N$.
\end{enumerate}
\end{assumption}

Notice that since $n \ge 2$ and $G(I_1)$ is strongly connected, every agent $i$ places positive weight on some other agent $j \neq i$ at some time $t$, which forces $1 \ge w_{ii}(t) + w_{ij}(t) \ge 2\eta$ and hence $\eta \in (0, 1/2]$. In particular, $\lambda := \log(1/\eta) \ge \log 2 > 0$.

Assumption~\ref{ass:main} implies the more general \emph{infinite flow property}, introduced by \citet{TouriNedic2011}, which asserts that
\[
\sum_{t=0}^\infty \sum_{i \in S, \, j \notin S} \bigl(w_{ij}(t) + w_{ji}(t)\bigr) = \infty
\]
for every nonempty proper subset $S \subset N$. Indeed, under Assumption~\ref{ass:main}, for each nonempty proper $S \subset N$ and each epoch $I_k$ ($k \ge 1$), strong connectivity yields $i \in S$, $j \notin S$, and $t_k \in I_k$ such that $w_{ij}(t_k) \ge \eta$. In heuristic terms, the infinite flow property requires that information is transmitted infinitely often, whereas Assumption~\ref{ass:main} addresses the speed at which information is transmitted, as reflected in the epoch durations $\Delta_k := \tau_{k}-\tau_{k-1}$, $k\geq 1$.

Under the infinite flow property, \emph{self-confidence} ($w_{ii}(t) \ge \eta$ for all $i \in N$ and $t \ge 0$) together with the \emph{cut-balance} condition
\begin{equation} \label{eq:cut_balance}
\begin{gathered}
\exists K \ge 1 : \forall S \subset N, \; \forall t \ge 0, \\
\sum_{i \in S} \sum_{j \in N \setminus S} w_{ij}(t) \le K \sum_{i \in N \setminus S} \sum_{j \in S} w_{ij}(t)
\end{gathered}
\end{equation}
suffices for consensus \citep{HendrickxTsitsiklis2013, BoloukiMalhame2015}; see also \citet{TouriNedic2014}. Indeed, since only finitely many edges cross each cut, infinite flow implies that the graph of edges carrying infinite total weight is connected, and the convergence theorem of \citet{HendrickxTsitsiklis2013} applies. In particular, Assumption~\ref{ass:main} together with \eqref{eq:cut_balance} guarantees consensus regardless of the epoch durations $\{\Delta_k:k \geq 1\}$.

The cut-balance condition, introduced by \citet{HendrickxTsitsiklis2013}, captures symmetric matrices, doubly stochastic matrices ($K=1$), and other forms of reciprocity. In contrast, when cut-balance is absent, classical discrete-time consensus theorems establish consensus under Assumption~\ref{ass:main} when the epoch durations are \emph{uniformly bounded}, $\Delta_k \le B < \infty$. This follows directly from the results of \citet{Moreau2005} and \citet{CaoMorseAnderson2008a}, which require only a directed spanning tree\footnote{A directed graph $G = (N, E)$ contains a \emph{directed spanning tree} (equivalently, is \emph{quasi-strongly connected}) if there exists a root agent $i_0 \in N$ such that for every $i \in N \setminus \{i_0\}$ there is a directed path $i_0 = v_0, v_1, \dots, v_s = i$ in $G$, meaning $(v_{h-1}, v_h) \in E$ for all $h = 1, \dots, s$. In particular, every strongly connected graph contains a directed spanning tree.} across bounded-length time intervals.

Several works relax these requirements in other directions, while retaining some form of reciprocity. \citet{TouriNedic2014} introduce a class $\mathcal{P}^*$ of stochastic chains, containing the cut-balanced chains, for which ergodicity is characterized by the infinite flow property under a feedback condition. \citet{MartinGirard2013} show, in continuous time, that consensus persists when the ratio of reciprocal interaction weights diverges slowly enough that a series of its negative powers diverges, a summability condition reminiscent of Proposition~\ref{prop:summ} below. \citet{Chazelle2011} bounds the convergence of bidirectional agreement systems via the total $s$-energy. The present paper assumes no reciprocity and asks instead how slowly strong connectivity may be renewed.

The current work focuses on the case where the communication epochs under Assumption~\ref{ass:main} expand with time, i.e., $\Delta_k \to \infty$ as $k \to \infty$. Our goal is to identify the scales at which the epochs may expand while still preserving consensus. In other words, we ask how fast information must be transmitted for consensus to be preserved.

\subsection{Main Findings and Structure}

Our first result gives a sufficient condition: consensus is guaranteed as long as the epochs grow at most logarithmically, with a suitable prefactor.

\begin{theorem}\label{Thm:1}
    Under Assumption~\ref{ass:main}, there exists a constant $c = c(n,\eta) > 0$ such that if $\Delta_k \le c \log k + \beta$ for all $k \ge 1$ and some constant $\beta \ge 1$, then $\{W(t)\}_{t \ge 0}$ achieves consensus.
\end{theorem}

The requirement $\beta \ge 1$ entails no loss of generality, since $\Delta_1 \ge 1$ and $c \log 1 = 0$. The proof of Theorem~\ref{Thm:1} is based on elementary expanding-set reachability arguments, which we place in context at the start of Section~\ref{sec:prelim}.

Our second main result affirms that for $n \ge 3$, the logarithmic scale is the sharp threshold scale guaranteeing consensus.

\begin{theorem}\label{Thm:2}
    Assume $n \ge 3$ and $\eta \in (0, 1/2]$. There exist constants $\rho > 0$ and $\beta > 0$ and a process $\{W(t)\}_{t \ge 0}$ satisfying Assumption~\ref{ass:main} such that:
    \begin{enumerate}
        \item[(a)] $\rho \log k \le \Delta_k \le \rho \log k + \beta$ for every $k \ge 1$;
        \item[(b)] $\{W(t)\}_{t \ge 0}$ does not achieve consensus.
    \end{enumerate}
\end{theorem}

In view of Theorems~\ref{Thm:1} and~\ref{Thm:2}, even strong epoch connectivity in Assumption~\ref{ass:main} fails to guarantee consensus once epochs expand at a sufficiently large logarithmic rate (whereas for $n = 2$, consensus holds unconditionally; see Remark~\ref{rem:n2}).

Our third result quantifies the speed of convergence when $\Delta_k$ grows sub-logarithmically.

\begin{theorem}\label{Thm:3}
    Suppose $\{W(t)\}_{t \ge 0}$ satisfies Assumption~\ref{ass:main} with $\Delta_k = o(\log k)$. Then $\{W(t)\}_{t \ge 0}$ achieves consensus. Moreover, for every starting time $t_0 \ge 0$, every initial profile $x(t_0) \in (\mathbb{R}^d)^n$ with consensus limit $x^* \in \mathbb{R}^d$, and every $\delta \in (0,1)$, there exist constants $C = C(x(t_0)) \ge 0$ and $t_\delta < \infty$ such that
    \[
    \|x_i(t) - x^*\| \le C \exp\!\left(-t^{1-\delta}\right), \qquad \forall i \in N,\; \forall t \ge t_\delta.
    \]
    In particular (taking $\delta = 1/2$), $\|x_i(t) - x^*\| = O\bigl(\exp(-\sqrt{t})\bigr)$ as $t \to \infty$.
\end{theorem}

Compared to the exponential convergence rates established under uniformly bounded horizons \citep{CaoMorseAnderson2008b, NedicOzdaglar2009}, Theorem~\ref{Thm:3} yields a stretched-exponential rate when epochs expand sub-logarithmically.

The remainder of this paper is organized as follows. Section~\ref{sec:prelim} sets up the multi-step weights and proves the block contraction lemma. It derives a general summability criterion. Section~\ref{sec:proof1} proves Theorem~\ref{Thm:1}. Section~\ref{sec:proof2} proves Theorem~\ref{Thm:2} via a leaky-relay network. Section~\ref{sec:proof3} proves Theorem~\ref{Thm:3}. Section~\ref{sec:open} concludes and summarizes the remaining open questions.

\emph{Notation:} $\mathbb{N}_0 = \{0,1,2,\dots\}$; $\log$ denotes the natural logarithm; $\|\cdot\|$ is the Euclidean norm on $\mathbb{R}^d$; $|S|$ is the cardinality of a finite set $S$; $\operatorname{conv}$ and $\operatorname{diam}$ denote convex hull and Euclidean diameter; $\lceil\cdot\rceil$ is the ceiling function. Throughout, $\nu := n-1$.

\section{Preliminaries and Block Contraction}\label{sec:prelim}

For integers $0 \le s \le s'$, define the multi-step transition matrix $A(s', s) := W(s'-1)W(s'-2)\cdots W(s)$ (with $A(s, s) := I$), and let $\alpha_{ij}(s', s) \ge 0$ denote its $(i,j)$-th entry. Each $A(s', s)$ is row-stochastic,
\begin{equation}\label{eq:multi}
x_i(s') = \sum_{j=1}^n \alpha_{ij}(s', s)\, x_j(s), \qquad \forall i \in N,
\end{equation}
and the entries satisfy the composition identity
\begin{equation}\label{eq:ck}
\alpha_{ij}(t_3, t_1) = \sum_{u=1}^n \alpha_{iu}(t_3, t_2)\, \alpha_{uj}(t_2, t_1)
\end{equation}
for all $0 \le t_1 \le t_2 \le t_3$.

For each coordinate $m \in \{1, \dots, d\}$, write $x_i^{(m)}(t)$ for the $m$-th component of $x_i(t)$.  Define
\begin{align*}
M^{(m)}(t) &:= \max_{i \in N} x_i^{(m)}(t), \qquad \mu^{(m)}(t) := \min_{i \in N} x_i^{(m)}(t), \\
R^{(m)}(t) &:= M^{(m)}(t) - \mu^{(m)}(t).
\end{align*}
Let $R(t) := (R^{(1)}(t), \dots, R^{(d)}(t)) \in \mathbb{R}^d$, and let $D(t) := \max_{i,j \in N} \|x_i(t) - x_j(t)\|$ denote the Euclidean diameter at time $t$.

\begin{lemma}[Monotonicity and vanishing diameter]\label{lem:mono}
Fix any starting time $t_0 \ge 0$ and initial profile $x(t_0) \in (\mathbb{R}^d)^n$. For all $t \ge t_0$:
\begin{enumerate}
    \item[(i)] For every $m \in \{1, \dots, d\}$, $M^{(m)}(t)$ is non-increasing, $\mu^{(m)}(t)$ is non-decreasing, and $R^{(m)}(t)$ is non-increasing.
    \item[(ii)] $D(t+1) \le D(t) \le \|R(t)\|$.
    \item[(iii)] If $D(t) \to 0$ as $t \to \infty$, then there exists a unique $x^* \in \mathbb{R}^d$ such that $\|x_i(t) - x^*\| \le D(t)$ for all $i \in N$ and $t \ge t_0$.
\end{enumerate}
\end{lemma}

\begin{proof}
(i) Since $x_i^{(m)}(t+1) = \sum_{j=1}^n w_{ij}(t) x_j^{(m)}(t)$ is a convex combination of $\{x_j^{(m)}(t)\}_{j=1}^n$, it lies in $[\mu^{(m)}(t), M^{(m)}(t)]$. Taking the maximum and minimum over $i$ gives $M^{(m)}(t+1) \le M^{(m)}(t)$ and $\mu^{(m)}(t+1) \ge \mu^{(m)}(t)$, so $R^{(m)}(t+1) \le R^{(m)}(t)$.

(ii) Let $X(t) := \operatorname{conv}\{x_1(t), \dots, x_n(t)\}$. Since the diameter of the convex hull of a finite set equals the largest distance between two of its points, $D(t) = \operatorname{diam} X(t)$. By row-stochasticity, $X(t+1) \subseteq X(t)$, so $D(t+1) = \operatorname{diam} X(t+1) \le \operatorname{diam} X(t) = D(t)$. Moreover, $|x_i^{(m)}(t) - x_j^{(m)}(t)| \le R^{(m)}(t)$ for every $m$ and every pair $i, j$, whence $D(t) \le \|R(t)\|$.

(iii) The sets $\{X(t)\}_{t \ge t_0}$ are nonempty, compact, and nested, with $\operatorname{diam} X(t) = D(t) \to 0$. By Cantor's intersection theorem, $\bigcap_{t \ge t_0} X(t) = \{x^*\}$ for a single point $x^* \in \mathbb{R}^d$. Since $x_i(t), x^* \in X(t)$, we have $\|x_i(t) - x^*\| \le \operatorname{diam} X(t) = D(t)$.
\end{proof}

To prove contraction across expanding epochs, we use the classical forward-reachability (expanding-set) argument from inhomogeneous Markov chains and time-varying consensus \citep{dobrushin1956, Hajnal1958, Tsitsiklis1984, Moreau2005, Seneta2006, CaoMorseAnderson2008a, NedicOzdaglar2009}. Starting from an arbitrary agent $j$, each strongly connected epoch enlarges the set of agents carrying a guaranteed weight on $j$ by at least one agent. Grouping epochs into blocks of $\nu = n - 1$ consecutive epochs ensures that every agent influences every other agent, producing a strictly positive block transition matrix and contracting every coordinate range.

For each block index $b \ge 1$ define the total duration of the $b$-th block of $\nu$ consecutive epochs by
\[
T_b := \tau_{b\nu} - \tau_{(b-1)\nu} = \sum_{\ell=1}^{\nu} \Delta_{(b-1)\nu + \ell}.
\]

\begin{lemma}[Forward propagation and block contraction]\label{lem:block}
Under Assumption~\ref{ass:main}, for every $b \ge 1$:
\begin{enumerate}
    \item[(i)] $\alpha_{ij}(\tau_{b\nu}, \tau_{(b-1)\nu}) \ge \eta^{T_b}$ for all $i, j \in N$.
    \item[(ii)] For every starting time $t_0 \le \tau_{(b-1)\nu}$ and every coordinate $m \in \{1, \dots, d\}$,
    \[
    R^{(m)}(\tau_{b\nu}) \le \bigl(1 - \eta^{T_b}\bigr) R^{(m)}(\tau_{(b-1)\nu}).
    \]
\end{enumerate}
\end{lemma}

\begin{proof}
Fix $b \ge 1$. Write $s_r := \tau_{(b-1)\nu + r}$ for $r = 0, 1, \dots, \nu$ and $d_r := s_r - s_{r-1} = \Delta_{(b-1)\nu + r}$ for $r = 1, \dots, \nu$, so that $\sum_{r=1}^{\nu} d_r = T_b$. Note that the $r$-th epoch of block $b$ is $I_{(b-1)\nu + r} = \{s_{r-1}, \dots, s_r - 1\}$.

First, observe two one-epoch lower bounds for any $r \in \{1, \dots, \nu\}$. By self-confidence (Assumption~\ref{ass:main}-1), retaining the self-loop at every step gives
\[
\alpha_{ii}(s_r, s_{r-1}) \ge \prod_{t=s_{r-1}}^{s_r - 1} w_{ii}(t) \ge \eta^{d_r}, \qquad \forall i \in N.
\]
Moreover, for any nonempty proper subset $S \subset N$, strong connectivity of $G(I_{(b-1)\nu + r})$ (Assumption~\ref{ass:main}-2) yields $u \in S$, $v \in N \setminus S$, and $t^* \in I_{(b-1)\nu + r}$ with $(u, v) \in E(t^*)$, so $w_{vu}(t^*) \ge \eta$. Retaining self-loops at $u$ before $t^*$ and at $v$ after $t^*$ gives
\begin{align*}
\alpha_{vu}(s_r, s_{r-1}) &\ge \Biggl(\prod_{t=t^*+1}^{s_r-1} w_{vv}(t)\Biggr) w_{vu}(t^*) \Biggl(\prod_{t=s_{r-1}}^{t^*-1} w_{uu}(t)\Biggr) \\
&\ge \eta^{d_r}.
\end{align*}

\emph{Proof of (i).} Fix $j \in N$ and define $S_0 := \{j\}$ and, for $r = 1, \dots, \nu$,
\[
S_r := \left\{i \in N : \alpha_{ij}(s_r, s_0) \ge \eta^{d_1 + \dots + d_r}\right\}.
\]
We claim by induction on $r$ that $|S_r| \ge \min\{r + 1, n\}$. For $r = 0$, $\alpha_{jj}(s_0, s_0) = 1$ gives $|S_0| = 1$. Suppose the claim holds for $r - 1$. For every $i \in S_{r-1}$, \eqref{eq:ck} and the self-loop bound yield
\begin{align*}
\alpha_{ij}(s_r, s_0) &\ge \alpha_{ii}(s_r, s_{r-1})\, \alpha_{ij}(s_{r-1}, s_0) \\
&\ge \eta^{d_r} \cdot \eta^{d_1 + \dots + d_{r-1}} = \eta^{d_1 + \dots + d_r},
\end{align*}
so $S_{r-1} \subseteq S_r$. If $S_{r-1} \neq N$, the cut-crossing bound applied to $S = S_{r-1}$ yields $u \in S_{r-1}$ and $v \in N \setminus S_{r-1}$ with $\alpha_{vu}(s_r, s_{r-1}) \ge \eta^{d_r}$; then \eqref{eq:ck} gives
\[
\alpha_{vj}(s_r, s_0) \ge \alpha_{vu}(s_r, s_{r-1})\, \alpha_{uj}(s_{r-1}, s_0) \ge \eta^{d_1 + \dots + d_r},
\]
so $v \in S_r \setminus S_{r-1}$ and $|S_r| \ge |S_{r-1}| + 1$. Thus $|S_\nu| = |S_{n-1}| = n$, meaning $S_\nu = N$. Since $j \in N$ was arbitrary, $\alpha_{ij}(s_\nu, s_0) \ge \eta^{T_b}$ for all $i, j \in N$.

\emph{Proof of (ii).} Fix a coordinate $m$ and any $j \in N$. For every $i \in N$, using \eqref{eq:multi}, part (i), and $x_u^{(m)}(s_0) \le M^{(m)}(s_0)$ for all $u \in N$, we obtain
\begin{align*}
x_i^{(m)}(s_\nu) &\le \alpha_{ij}(s_\nu, s_0) x_j^{(m)}(s_0) \\
&\quad + \bigl(1 - \alpha_{ij}(s_\nu, s_0)\bigr) M^{(m)}(s_0) \\
&= M^{(m)}(s_0) - \alpha_{ij}(s_\nu, s_0)\bigl(M^{(m)}(s_0) - x_j^{(m)}(s_0)\bigr) \\
&\le M^{(m)}(s_0) - \eta^{T_b}\bigl(M^{(m)}(s_0) - x_j^{(m)}(s_0)\bigr).
\end{align*}
Maximizing over $i \in N$ gives $M^{(m)}(s_\nu) \le M^{(m)}(s_0) - \eta^{T_b}\bigl(M^{(m)}(s_0) - x_j^{(m)}(s_0)\bigr)$. Symmetrically, using $x_u^{(m)}(s_0) \ge \mu^{(m)}(s_0)$ gives $\mu^{(m)}(s_\nu) \ge \mu^{(m)}(s_0) + \eta^{T_b}\bigl(x_j^{(m)}(s_0) - \mu^{(m)}(s_0)\bigr)$. Subtracting the second inequality from the first cancels $x_j^{(m)}(s_0)$ and yields $R^{(m)}(s_\nu) \le (1 - \eta^{T_b}) R^{(m)}(s_0)$.
\end{proof}

\begin{proposition}[Summability criterion]\label{prop:summ}
Suppose Assumption~\ref{ass:main} holds. Fix any starting time $t_0 \ge 0$, let $b_0 \ge 1$ be the smallest integer with $\tau_{(b_0 - 1)\nu} \ge t_0$. For $t \ge t_0$ define
\[
B(t) := \begin{cases}
\max\bigl\{b \ge b_0 - 1 : \tau_{b\nu} \le t\bigr\}, & t \ge \tau_{(b_0-1)\nu}, \\
b_0 - 1, & \text{otherwise.}
\end{cases}
\]
Then, with the empty sum taken as $0$,
\begin{equation}\label{eq:summ}
D(t) \le \|R(t_0)\| \exp\!\left(-\sum_{b=b_0}^{B(t)} \eta^{T_b}\right), \qquad \forall t \ge t_0.
\end{equation}
In particular, if $\sum_{b=1}^{\infty} \eta^{T_b} = \infty$, then $\{W(t)\}_{t \ge 0}$ achieves consensus.
\end{proposition}

\begin{proof}
If $B(t) = b_0 - 1$, then \eqref{eq:summ} reduces to $D(t) \le \|R(t_0)\|$, which follows from $D(t) \le D(t_0) \le \|R(t_0)\|$ by repeated application of Lemma~\ref{lem:mono}(ii). If $B(t) \ge b_0$, iterating Lemma~\ref{lem:block}(ii) from $b = b_0$ to $B(t)$ and using Lemma~\ref{lem:mono}(i) gives, for every coordinate $m$,
\begin{align*}
R^{(m)}(\tau_{B(t)\nu}) &\le R^{(m)}(\tau_{(b_0-1)\nu}) \prod_{b=b_0}^{B(t)} \bigl(1 - \eta^{T_b}\bigr) \\
&\le R^{(m)}(t_0) \prod_{b=b_0}^{B(t)} \bigl(1 - \eta^{T_b}\bigr).
\end{align*}
Taking Euclidean norms and applying Lemma~\ref{lem:mono}(ii) together with the elementary bound $1 - u \le e^{-u}$ yields
\begin{align*}
D(t) &\le D(\tau_{B(t)\nu}) \le \|R(\tau_{B(t)\nu})\| \le \|R(t_0)\| \prod_{b=b_0}^{B(t)} \bigl(1 - \eta^{T_b}\bigr) \\
&\le \|R(t_0)\| \exp\!\left(-\sum_{b=b_0}^{B(t)} \eta^{T_b}\right).
\end{align*}
Since every $\tau_{b\nu}$ is finite, $B(t) \to \infty$ as $t \to \infty$. Hence $\sum_{b=1}^{\infty} \eta^{T_b} = \infty$ implies $D(t) \to 0$. Lemma~\ref{lem:mono}(iii) yields consensus.
\end{proof}

\section{Proof of Theorem~\ref{Thm:1}}\label{sec:proof1}

\begin{proof}[Proof of Theorem~\ref{Thm:1}]
Set $c := \frac{1}{\nu \lambda} > 0$. Since $\eta = e^{-\lambda}$, we have
\[
\eta^{c \log k} = \exp\!\bigl(-c \lambda \log k\bigr) = k^{-1/\nu}, \qquad \forall k \ge 1.
\]
Because $\eta \in (0, 1)$, the hypothesis $\Delta_k \le c \log k + \beta$ gives $\eta^{\Delta_k} \ge \eta^{c \log k + \beta} = \eta^{\beta} k^{-1/\nu}$ for every $k \ge 1$. For each block $b \ge 1$, its $\nu$ epoch indices satisfy $1 \le (b-1)\nu + \ell \le b\nu$, so
\[
\eta^{T_b}
= \prod_{\ell=1}^{\nu} \eta^{\Delta_{(b-1)\nu + \ell}}
\ge \prod_{\ell=1}^{\nu} \eta^{\beta} (b\nu)^{-1/\nu}
= \frac{\eta^{\nu \beta}}{\nu} \cdot \frac{1}{b}.
\]
Since $\sum_{b=1}^{\infty} \frac{1}{b} = \infty$ and $\frac{\eta^{\nu \beta}}{\nu} > 0$, we obtain $\sum_{b=1}^{\infty} \eta^{T_b} = \infty$. Proposition~\ref{prop:summ} establishes consensus.
\end{proof}

\section{Proof of Theorem~\ref{Thm:2}: The Leaky-Relay Network}\label{sec:proof2}

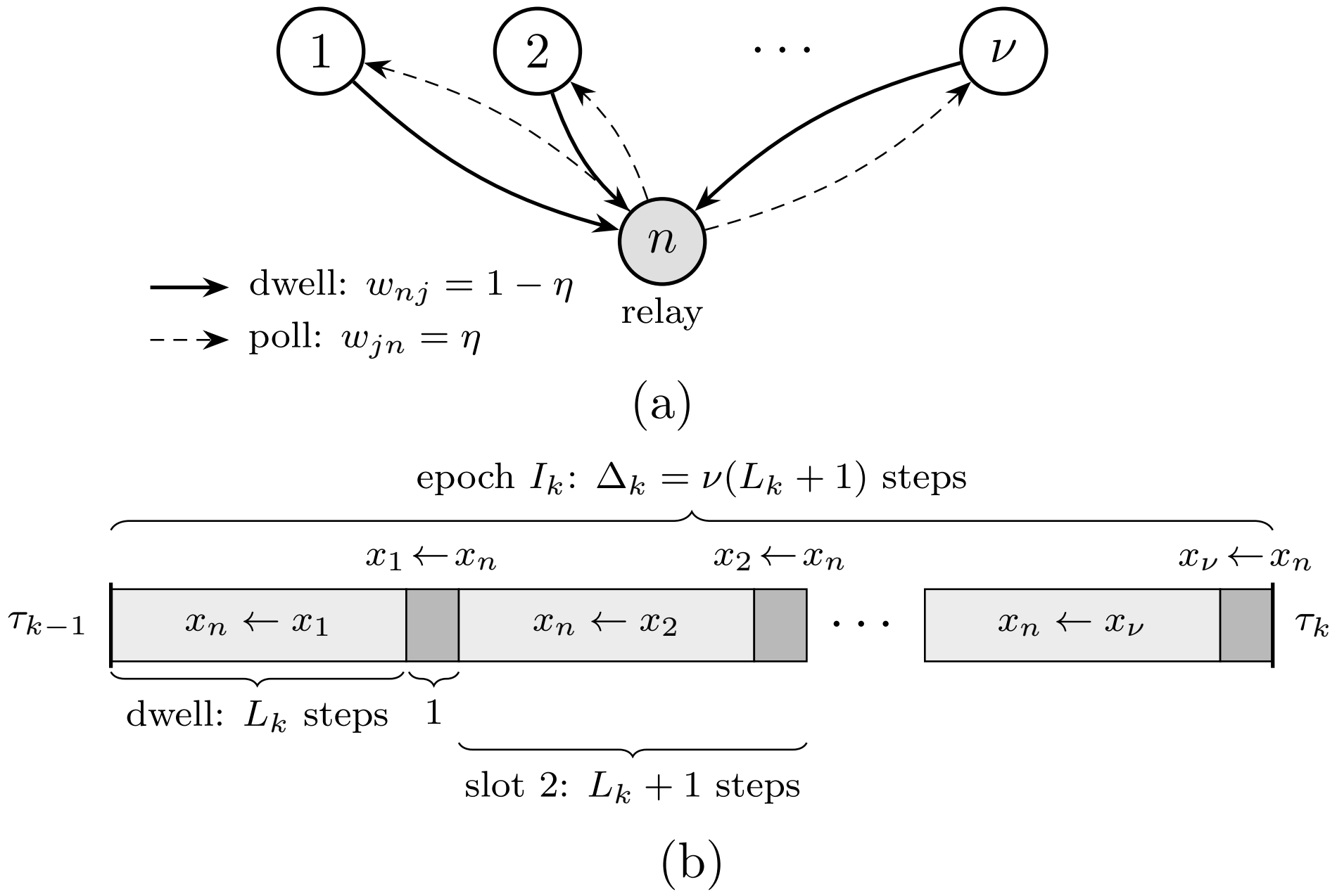
\begin{figure}[!t]
\centering
\resizebox{0.9\textwidth}{!}{%
\begin{tikzpicture}[
  >={Stealth[length=2mm]},
  agent/.style={circle,draw,thick,minimum size=6.5mm,inner sep=0pt,font=\small},
  lbl/.style={font=\scriptsize}]
  \node[agent,fill=gray!25] (n) at (0,0) {$n$};
  \node[agent] (l1) at (-2.6,1.45) {$1$};
  \node[agent] (l2) at (-0.95,1.45) {$2$};
  \node at (0.95,1.45) {$\cdots$};
  \node[agent] (lv) at (2.6,1.45) {$\nu$};
  \foreach \l in {l1,l2,lv}{
    \draw[->,thick] (\l) to[bend right=14] (n);
    \draw[->,densely dashed] (n) to[bend right=14] (\l);
  }
  \node[lbl] at (0,-0.55) {relay};
  \draw[->,thick] (-3.9,-0.35) -- (-3.3,-0.35) node[lbl,right] {dwell: $w_{nj}=1-\eta$};
  \draw[->,densely dashed] (-3.9,-0.75) -- (-3.3,-0.75) node[lbl,right] {poll: $w_{jn}=\eta$};
  \node[font=\small] at (0,-1.25) {(a)};
  \begin{scope}[yshift=-3.2cm, xshift=-4.2cm]
    \def\h{0.55}
    \fill[gray!15] (0,0) rectangle (2.25,\h); \draw (0,0) rectangle (2.25,\h);
    \fill[gray!55] (2.25,0) rectangle (2.65,\h); \draw (2.25,0) rectangle (2.65,\h);
    \node[lbl] at (1.125,\h/2) {$x_n \leftarrow x_1$};
    \fill[gray!15] (2.65,0) rectangle (4.9,\h); \draw (2.65,0) rectangle (4.9,\h);
    \fill[gray!55] (4.9,0) rectangle (5.3,\h); \draw (4.9,0) rectangle (5.3,\h);
    \node[lbl] at (3.775,\h/2) {$x_n \leftarrow x_2$};
    \node at (5.75,\h/2) {$\cdots$};
    \fill[gray!15] (6.2,0) rectangle (8.45,\h); \draw (6.2,0) rectangle (8.45,\h);
    \fill[gray!55] (8.45,0) rectangle (8.85,\h); \draw (8.45,0) rectangle (8.85,\h);
    \node[lbl] at (7.325,\h/2) {$x_n \leftarrow x_\nu$};
    \node[lbl,above] at (2.45,\h) {$x_1\!\leftarrow\! x_n$};
    \node[lbl,above] at (5.1,\h) {$x_2\!\leftarrow\! x_n$};
    \node[lbl,above] at (8.65,\h) {$x_\nu\!\leftarrow\! x_n$};
    \draw[decorate,decoration={brace,mirror,amplitude=3pt}] (0,-0.08) -- (2.23,-0.08)
      node[midway,below=2pt,lbl] {dwell: $L_k$ steps};
    \draw[decorate,decoration={brace,mirror,amplitude=3pt}] (2.27,-0.08) -- (2.65,-0.08)
      node[midway,below=2pt,lbl] {$1$};
    \draw[decorate,decoration={brace,mirror,amplitude=3pt}] (2.65,-0.62) -- (5.3,-0.62)
      node[midway,below=2pt,lbl] {slot $2$: $L_k+1$ steps};
    \draw[thick] (0,-0.05) -- (0,\h+0.05);
    \draw[thick] (8.85,-0.05) -- (8.85,\h+0.05);
    \node[lbl,left] at (-0.02,\h/2) {$\tau_{k-1}$};
    \node[lbl,right] at (8.87,\h/2) {$\tau_k$};
    \draw[decorate,decoration={brace,amplitude=4pt}] (0,\h+0.45) -- (8.85,\h+0.45)
      node[midway,above=3pt,lbl] {epoch $I_k$: $\Delta_k=\nu(L_k+1)$ steps};
    \node[font=\small] at (4.425,-1.55) {(b)};
  \end{scope}
\end{tikzpicture}}
\caption{Leaky-relay network used in the proof of Theorem~\ref{Thm:2}. (a) Star topology: leaves $1,\dots,\nu$ interact only with the relay $n$. (b) Schedule within epoch $I_k$: in slot $j$, the relay averages toward leaf $j$ for $L_k$ dwell steps (weight $1-\eta$ on $x_j$, light), after which leaf $j$ polls the relay once (weight $\eta$ on $x_n$, dark). All other agents keep their values.}
\label{fig:relay}
\end{figure}

We prove Theorem~\ref{Thm:2} using a leaky-relay star network with $\nu = n - 1 \ge 2$ leaf agents $1, \dots, \nu$ and a single relay agent $n$. Leaves never interact directly; all information between them passes through the relay. The topology and the schedule within one epoch are depicted in Fig.~\ref{fig:relay}.

\begin{proof}[Proof of Theorem~\ref{Thm:2}]
Fix $n \ge 3$ and $\eta \in (0, 1/2]$, and set $\nu := n - 1 \ge 2$. Define
\[
\kappa := \frac{2}{\lambda}, \quad L_k := \lceil \kappa \log k \rceil + 2, \quad \Delta_k := \nu(L_k + 1), \quad k \ge 1,
\]
with $\tau_0 := 0$ and $\tau_k := \tau_{k-1} + \Delta_k$. Since $\kappa \log k + 2 \le L_k < \kappa \log k + 3$, multiplying by $\nu$ gives $\nu \kappa \log k + 3\nu \le \Delta_k < \nu \kappa \log k + 4\nu$. Setting $\rho := \nu \kappa = \frac{2(n-1)}{\lambda}$ and $\beta := 4\nu$, we obtain $\rho \log k \le \Delta_k \le \rho \log k + \beta$ for every $k \ge 1$, establishing~(a).

\emph{Schedule on epoch $I_k = \{\tau_{k-1}, \dots, \tau_k - 1\}$.} Divide $I_k$ into $\nu$ consecutive slots $j = 1, \dots, \nu$ of length $L_k + 1$ each. Slot $j$ consists of two phases (Fig.~\ref{fig:relay}(b)):
\begin{itemize}
    \item \emph{Dwell ($L_k$ steps):} Relay $n$ updates via $x_n(t+1) = \eta x_n(t) + (1-\eta) x_j(t)$; all other agents stay fixed ($w_{ii}(t) = 1$).
    \item \emph{Poll ($1$ step):} Leaf $j$ updates via $x_j(t+1) = (1-\eta) x_j(t) + \eta x_n(t)$; all other agents stay fixed.
\end{itemize}
Every positive entry of every $W(t)$ lies in $\{\eta, 1-\eta, 1\}$. Since $\eta \le 1/2$ we have $1 - \eta \ge \eta$. Thus Assumption~\ref{ass:main}-1 holds. During $I_k$, the dwell steps activate $(j, n)$ and the poll step activates $(n, j)$ for every leaf $j \in \{1, \dots, \nu\}$, so there is a directed path between any two agents in $N$ (via $n$). Hence $G(I_k)$ is strongly connected, and Assumption~\ref{ass:main}-2 holds.

\emph{Failure of consensus.} Initialize the process at $t_0 = 0$ with scalar opinions (or embed in the first coordinate if $d > 1$) satisfying $x_1(0) = 0$, $x_2(0) = 1$, and $x_i(0) \in [0, 1]$ for all $i \in N$. By Lemma~\ref{lem:mono}(i), $x_i(t) \in [0, 1]$ for all $i \in N$ and $t \ge 0$.

Fix an epoch $k \ge 1$ and a slot $j \in \{1, \dots, \nu\}$. Let $y$ and $z$ denote the values of leaf $j$ and relay $n$ at the beginning of slot $j$. During the $L_k$ dwell steps, leaf $j$ stays fixed at $y$ while the relay satisfies $x_n(t+1) - y = \eta(x_n(t) - y)$. Iterating over the $L_k$ steps, the relay value $z'$ at the end of the dwell phase satisfies
\[
|z' - y| = \eta^{L_k} |z - y| \le \eta^{L_k},
\]
since $z, y \in [0, 1]$. At the poll step, leaf $j$ updates to $y' = (1-\eta)y + \eta z' = y + \eta(z' - y)$, so $|y' - y| = \eta|z' - y| \le \eta \cdot \eta^{L_k}$. Leaf $j$ does not move at any other step of epoch $I_k$.

Since $L_k \ge \kappa \log k + 2$ and $\eta = e^{-\lambda}$ with $\lambda \kappa = 2$, we have
\[
\eta^{L_k} \le \eta^{\kappa \log k + 2} = \eta^2 e^{-\lambda \kappa \log k} = \eta^2 e^{-2\log k} = \eta^2 k^{-2}.
\]
Using the bound $\sum_{k=1}^{\infty} k^{-2} = \frac{\pi^2}{6} < 2$, and noting that leaf $j$ updates at most once per epoch, summing its single-epoch displacements gives, for every $j \in \{1, \dots, \nu\}$ and all $t \ge 0$,
\[
|x_j(t) - x_j(0)| \le \eta \sum_{k=1}^{\infty} \eta^{L_k} \le \eta \sum_{k=1}^{\infty} \eta^2 k^{-2} < 2\eta^3 \le \frac{1}{4},
\]
where the last inequality uses $\eta \le 1/2$. Since $\nu = n - 1 \ge 2$, applying this bound to leaves $1$ and $2$ gives
\begin{align*}
|x_1(t) - x_2(t)| &\ge |x_1(0) - x_2(0)| - |x_1(t) - x_1(0)| \\
&\quad - |x_2(t) - x_2(0)| \\
&> 1 - \tfrac{1}{4} - \tfrac{1}{4} = \tfrac{1}{2}
\end{align*}
for all $t \ge 0$. Hence $\{W(t)\}_{t \ge 0}$ does not achieve consensus, proving~(b).
\end{proof}

\begin{remark}[Why $n \ge 3$ is necessary]\label{rem:n2}
For $n = 2$, Assumption~\ref{ass:main} guarantees consensus for \emph{every} sequence of epoch durations $\{\Delta_k\}_{k \ge 1}$. Indeed, writing $p_t := w_{12}(t)$ and $q_t := w_{21}(t)$, one step gives
\[
x_1(t+1) - x_2(t+1) = (1 - p_t - q_t)\bigl(x_1(t) - x_2(t)\bigr),
\]
so $D(t+1) = |1 - p_t - q_t|\, D(t)$. Whenever at least one of $p_t, q_t$ is positive, Assumption~\ref{ass:main}-1 implies $p_t, q_t \in [0, 1-\eta]$ with $\max(p_t, q_t) \ge \eta$; hence $\eta \le p_t + q_t \le 2(1-\eta)$, which gives
\[
-(1-\eta) < 2\eta - 1 \le 1 - p_t - q_t \le 1 - \eta,
\]
and therefore $|1 - p_t - q_t| \le 1 - \eta$. Every strongly connected epoch $I_k$ contains at least one such step $s \in I_k$. Thus, for any starting time $t_0 \ge 0$, letting $k_0 \ge 0$ be minimal with $\tau_{k_0} \ge t_0$, Lemma~\ref{lem:mono}(ii) yields $D(\tau_k) \le D(s+1) \le (1-\eta)D(s) \le (1-\eta)D(\tau_{k-1})$ for all $k > k_0$. Iterating gives $D(\tau_k) \le (1-\eta)^{k - k_0} D(\tau_{k_0}) \to 0$, whence $D(t) \to 0$, and Lemma~\ref{lem:mono}(iii) establishes consensus.
\end{remark}

\section{Proof of Theorem~\ref{Thm:3}}\label{sec:proof3}

\begin{proof}[Proof of Theorem~\ref{Thm:3}]
Fix any starting time $t_0 \ge 0$, initial profile $x(t_0) \in (\mathbb{R}^d)^n$, and $\delta \in (0,1)$. Let $b_0$ and $B(t)$ be as in Proposition~\ref{prop:summ}. Since $\Delta_k = o(\log k)$, there exists an integer $b_1 \ge \max\{b_0, 2\}$ such that
\begin{equation}\label{eq:sublog_tail}
\Delta_k \le \frac{\delta}{2\nu\lambda}\log k, \qquad \forall k > (b_1 - 1)\nu.
\end{equation}

Now take any $t \ge \tau_{b_1\nu}$. Define
\[
\Lambda(t) := \frac{\delta}{2\lambda}\log t.
\]
Because every epoch has length $\Delta_k \ge 1$, we have $\tau_m \ge m$ for all $m \ge 0$. In particular, $t \ge \tau_{b_1\nu} \ge b_1\nu \ge 2\nu$, which ensures both $t \ge 2$ (so $\Lambda(t) > 0$) and $t \ge \nu$. Moreover, since $b_1 \ge b_0$, the definition of $B(t)$ gives $B(t) \ge b_1$ and $\tau_{B(t)\nu} \le t < \tau_{(B(t)+1)\nu}$, whence $B(t)\nu \le \tau_{B(t)\nu} \le t$.

We apply \eqref{eq:sublog_tail} to the epochs of blocks $b_1, \dots, B(t) + 1$:
\begin{itemize}
    \item For every $b \in \{b_1, \dots, B(t)\}$, each epoch index $k = (b-1)\nu + \ell$ satisfies $(b_1 - 1)\nu < k \le B(t)\nu \le t$, so $\Delta_k \le \Lambda(t)/\nu$. Summing over $\ell = 1, \dots, \nu$ yields $T_b \le \Lambda(t)$.
    \item For $b = B(t) + 1$, each epoch index $k = B(t)\nu + \ell$ satisfies $(b_1 - 1)\nu < k \le t + \nu \le 2t \le t^2$ (as $t \ge \nu$ and $t \ge 2$), so $\Delta_k \le \frac{\delta}{2\nu\lambda}\log(t^2) = 2\Lambda(t)/\nu$. Summing over $\ell = 1, \dots, \nu$ yields $T_{B(t)+1} \le 2\Lambda(t)$.
\end{itemize}

For every $b \in \{b_1, \dots, B(t)\}$, since $0 < T_b \le \Lambda(t)$ and $\eta \in (0, 1)$, we have both $1 \ge T_b / \Lambda(t)$ and
\begin{align*}
\eta^{T_b} \ge \eta^{\Lambda(t)} &= \exp\!\bigl(-\lambda\Lambda(t)\bigr) \\
&= \exp\!\left(-\frac{\delta}{2}\log t\right) = t^{-\delta/2},
\end{align*}
and therefore $\eta^{T_b} \ge \frac{t^{-\delta/2}}{\Lambda(t)}\, T_b$. Summing over $b = b_1, \dots, B(t)$ telescopes $\sum_{b=b_1}^{B(t)} T_b = \tau_{B(t)\nu} - \tau_{(b_1-1)\nu}$:
\[
\sum_{b=b_0}^{B(t)} \eta^{T_b}
\ge \sum_{b=b_1}^{B(t)} \eta^{T_b}
\ge \frac{t^{-\delta/2}}{\Lambda(t)}\bigl(\tau_{B(t)\nu} - \tau_{(b_1-1)\nu}\bigr).
\]
Since $\tau_{B(t)\nu} = \tau_{(B(t)+1)\nu} - T_{B(t)+1} > t - 2\Lambda(t)$, it follows that
\[
\sum_{b=b_0}^{B(t)} \eta^{T_b}
> \frac{t^{-\delta/2}}{\Lambda(t)}\bigl(t - 2\Lambda(t) - \tau_{(b_1-1)\nu}\bigr).
\]
As $t \to \infty$, we have $\frac{2\Lambda(t) + \tau_{(b_1-1)\nu}}{t} \to 0$ and $\frac{t^{\delta/2}}{\log t} \to \infty$. Thus there exists $t_\delta \ge \tau_{b_1\nu}$ such that, for all $t \ge t_\delta$, both $2\Lambda(t) + \tau_{(b_1-1)\nu} \le t/2$ and $\frac{\lambda}{\delta}\cdot\frac{t^{\delta/2}}{\log t} \ge 1$. For every $t \ge t_\delta$, substituting $2\Lambda(t) = \frac{\delta}{\lambda}\log t$ yields
\begin{align*}
\sum_{b=b_0}^{B(t)} \eta^{T_b}
&\ge \frac{t^{-\delta/2}}{\Lambda(t)} \cdot \frac{t}{2} \\
&= t^{1-\delta} \cdot \frac{\lambda}{\delta} \cdot \frac{t^{\delta/2}}{\log t}
\ge t^{1-\delta}.
\end{align*}
By Proposition~\ref{prop:summ}, $D(t) \le \|R(t_0)\|\exp(-t^{1-\delta})$ for all $t \ge t_\delta$. In particular $D(t) \to 0$, so Lemma~\ref{lem:mono}(iii) gives a unique consensus limit $x^* \in \mathbb{R}^d$ satisfying $\|x_i(t) - x^*\| \le D(t) \le C\exp(-t^{1-\delta})$ for all $i \in N$ and $t \ge t_\delta$, with $C := \|R(t_0)\|$.
\end{proof}

\begin{remark}[No exponential rate under expanding epochs]\label{rem:noexp}
The stretched-exponential rate in Theorem~\ref{Thm:3} cannot, in general, be improved to an exponential one. Let $n \ge 3$ and $\eta \in (0,1/2]$, and run the leaky-relay schedule of the proof of Theorem~\ref{Thm:2}, with the same initial profile, but with integers $L_k \ge 2$ such that $L_k \to \infty$ and $L_k = o(\log k)$ (e.g., $L_k := \lceil \sqrt{\log k}\,\rceil + 2$), and $\Delta_k := \nu(L_k + 1)$. Assumption~\ref{ass:main} holds as in that proof, and $\Delta_k = o(\log k)$, so consensus holds by Theorem~\ref{Thm:3}. Let $\Gamma(t) := \max_{j \le \nu} x_j(t) - \min_{j \le \nu} x_j(t)$ be the range of the leaves, and set $a_k := D(\tau_k)$ and $g_k := \Gamma(\tau_k)$, so that $a_0 = g_0 = 1$. At the start of each slot of epoch $k$, the gap between the active leaf and the relay is at most $a_{k-1}$ by Lemma~\ref{lem:mono}(ii); the dwell phase shrinks it by the factor $\eta^{L_k}$, and the poll moves the leaf by $\eta$ times the remaining gap. Hence, in epoch $k$, each leaf moves once, by at most $\eta^{L_k+1}a_{k-1}$. Moreover, the poll of leaf $\nu$ ends epoch $k$ and shrinks the remaining gap by the factor $1-\eta$, so at time $\tau_k$ the relay lies within $\eta^{L_k}a_{k-1}$ of leaf $\nu$. Therefore $g_k \ge g_{k-1} - 2\eta^{L_k+1}a_{k-1}$ and $a_k \le g_k + \eta^{L_k}a_{k-1}$. Since $\eta \le 1/2$ and $L_k \ge 2$ give $\eta^{L_k} \le 1/4$ and $4\eta^{L_k+1} \le 1/2$, induction gives $a_k \le 2g_k$, and consequently $g_k \ge (1 - 4\eta^{L_k+1})g_{k-1}$. Using $1 - u \ge e^{-2u}$ for $u \in [0,1/2]$, we get $D(\tau_k) \ge g_k \ge \exp\bigl(-8\sum_{r=1}^{k}\eta^{L_r+1}\bigr)$. For $\tau_{k-1} \le t < \tau_k$, Lemma~\ref{lem:mono}(ii) gives $D(t) \ge D(\tau_k)$, while $t \ge \tau_{k-1} \ge k-1$. Since $k \to \infty$ as $t \to \infty$ and $\eta^{L_r+1} \to 0$, it follows that $-\log D(t) = o(t)$. Thus there are no constants $C, \gamma > 0$ with $\|x_i(t) - x^*\| \le C e^{-\gamma t}$ for all $i \in N$ and all sufficiently large $t$, since this would give $D(t) \le 2Ce^{-\gamma t}$.
\end{remark}

\section{Conclusion and Open Problems}\label{sec:open}

We have shown that, without reciprocity, the logarithmic scale is the critical growth scale for the durations of strongly connected communication epochs: consensus is guaranteed when $\Delta_k \le c\log k + \beta$, may fail when $\Delta_k = \Theta(\log k)$ for $n \ge 3$, and is reached at a stretched-exponential rate when $\Delta_k = o(\log k)$. Two natural questions remain open:
\begin{enumerate}
    \item \emph{Sharp logarithmic prefactor:} Under Assumption~\ref{ass:main} with $n \ge 3$, Theorem~\ref{Thm:1} guarantees consensus when $\Delta_k \le c \log k + \beta$ with $c = \frac{1}{(n-1)\lambda}$, whereas the leaky-relay construction of Theorem~\ref{Thm:2} produces non-convergence for $\rho = \frac{2(n-1)}{\lambda}$ (and, by replacing $\kappa = 2/\lambda$ with any $\kappa > 1/\lambda$ and a sufficiently large additive constant in $L_k$, for every $\rho > \frac{n-1}{\lambda}$). Determining the exact worst-case critical prefactor over all networks satisfying Assumption~\ref{ass:main} remains open.
    \item \emph{Quasi-strong connectivity:} Extending Theorems~\ref{Thm:1}--\ref{Thm:3} to the weaker setting where each epoch union graph $G(I_k)$ is only required to contain a directed spanning tree (as in \citealp{Moreau2005, CaoMorseAnderson2008a}) is a natural direction for further work.
\end{enumerate}


\begin{thebibliography}{99}

\bibitem[Bolouki and Malham\'e(2015)]{BoloukiMalhame2015}
S.~Bolouki and R.~P. Malham\'e, ``Linear consensus algorithms based on balanced asymmetric chains,'' \emph{IEEE Trans. Autom. Control}, vol.~60, no.~10, pp.~2808--2812, 2015.

\bibitem[Cao et~al.(2008a)]{CaoMorseAnderson2008a}
M.~Cao, A.~S. Morse, and B.~D.~O. Anderson, ``Reaching a consensus in a dynamically changing environment: A graphical approach,'' \emph{SIAM J. Control Optim.}, vol.~47, no.~2, pp.~575--600, 2008.

\bibitem[Cao et~al.(2008b)]{CaoMorseAnderson2008b}
M.~Cao, A.~S. Morse, and B.~D.~O. Anderson, ``Reaching a consensus in a dynamically changing environment: Convergence rates, measurement delays, and asynchronous events,'' \emph{SIAM J. Control Optim.}, vol.~47, no.~2, pp.~601--623, 2008.

\bibitem[Chazelle(2011)]{Chazelle2011}
B.~Chazelle, ``The total $s$-energy of a multiagent system,'' \emph{SIAM J. Control Optim.}, vol.~49, no.~4, pp.~1680--1706, 2011.

\bibitem[DeGroot(1974)]{DeGroot1974}
M.~H. DeGroot, ``Reaching a consensus,'' \emph{J. Amer. Statist. Assoc.}, vol.~69, no.~345, pp.~118--121, 1974.

\bibitem[Dobrushin(1956)]{dobrushin1956}
R.~L. Dobrushin, ``Central limit theorem for nonstationary Markov chains. I,'' \emph{Theory Probab. Appl.}, vol.~1, no.~1, pp.~65--80, 1956.

\bibitem[Hajnal(1958)]{Hajnal1958}
J.~Hajnal, ``Weak ergodicity in non-homogeneous Markov chains,'' \emph{Proc. Cambridge Philos. Soc.}, vol.~54, no.~2, pp.~233--246, 1958.

\bibitem[Hendrickx and Tsitsiklis(2013)]{HendrickxTsitsiklis2013}
J.~M. Hendrickx and J.~N. Tsitsiklis, ``Convergence of type-symmetric and cut-balanced consensus seeking systems,'' \emph{IEEE Trans. Autom. Control}, vol.~58, no.~1, pp.~214--218, 2013.

\bibitem[Martin and Girard(2013)]{MartinGirard2013}
S.~Martin and A.~Girard, ``Continuous-time consensus under persistent connectivity and slow divergence of reciprocal interaction weights,'' \emph{SIAM J. Control Optim.}, vol.~51, no.~3, pp.~2568--2584, 2013.

\bibitem[Moreau(2005)]{Moreau2005}
L.~Moreau, ``Stability of multiagent systems with time-dependent communication links,'' \emph{IEEE Trans. Autom. Control}, vol.~50, no.~2, pp.~169--182, 2005.

\bibitem[Nedi\'c and Ozdaglar(2009)]{NedicOzdaglar2009}
A.~Nedi\'c and A.~Ozdaglar, ``Distributed subgradient methods for multi-agent optimization,'' \emph{IEEE Trans. Autom. Control}, vol.~54, no.~1, pp.~48--61, 2009.

\bibitem[Seneta(2006)]{Seneta2006}
E.~Seneta, \emph{Non-Negative Matrices and Markov Chains}. New York, NY, USA: Springer, 2006.

\bibitem[Touri and Nedi\'c(2011)]{TouriNedic2011}
B.~Touri and A.~Nedi\'c, ``On ergodicity, infinite flow, and consensus in random models,'' \emph{IEEE Trans. Autom. Control}, vol.~56, no.~7, pp.~1593--1605, 2011.

\bibitem[Touri and Nedi\'c(2014)]{TouriNedic2014}
B.~Touri and A.~Nedi\'c, ``Product of random stochastic matrices,'' \emph{IEEE Trans. Autom. Control}, vol.~59, no.~2, pp.~437--448, 2014.

\bibitem[Tsitsiklis(1984)]{Tsitsiklis1984}
J.~N. Tsitsiklis, ``Problems in decentralized decision making and computation,'' Ph.D. dissertation, Dept. Elect. Eng. Comput. Sci., Massachusetts Inst. Technol., Cambridge, MA, USA, 1984.

\end{thebibliography}
\end{document}